\documentclass[conference]{IEEEtran}
\IEEEoverridecommandlockouts

\usepackage{cite}
\usepackage{amsmath,amssymb,amsfonts}
\usepackage{tabularx}
\usepackage{tabularray}
\usepackage{algorithmic}
\usepackage{graphicx}
\usepackage{textcomp}
\usepackage{xcolor}
\usepackage{xurl}
\usepackage{algorithm}
\usepackage{algorithmic}
\usepackage{subcaption}
\usepackage{booktabs}
\usepackage{colortbl}
\definecolor{EcoHighlight}{RGB}{255,228,228}
\usepackage{pifont}
\usepackage[most]{tcolorbox}

\newcommand{\cmark}{\textcolor{green!60!black}{\ding{51}}}
\newcommand{\xmark}{\textcolor{red!80!black}{\ding{55}}}

\definecolor{zerogray}{HTML}{E8EAED}     
\definecolor{partialblue}{HTML}{28648B}  
\definecolor{fullorange}{HTML}{EDAA55}   
\newcommand{\rqoneswatch}[1]{\textcolor{#1}{\rule{1.3ex}{1.3ex}}}

\definecolor{rqTwoNone}{HTML}{948997}
\definecolor{rqTwoPartial}{HTML}{A188AB}
\definecolor{rqTwoComplete}{HTML}{684772}
\newcommand{\cbox}[1]{\textcolor{#1}{\rule{0.8em}{0.8em}}}

\usepackage{amssymb}

\usepackage{framed}
\newenvironment{challengebox}
{%
  \setlength{\fboxsep}{10pt}%
  \MakeFramed{\advance\hsize-\width\FrameRestore}%
  \noindent\normalsize\itshape\ignorespaces
}
{%
  \par\endMakeFramed
}

\usepackage[hidelinks]{hyperref}
\def\BibTeX{{\rm B\kern-.05em{\sc i\kern-.025em b}\kern-.08em
    T\kern-.1667em\lower.7ex\hbox{E}\kern-.125emX}}

\begin{document}

\title{``Share the Skill but Keep the Know-How'': Selective Remote Execution for Agent Skills}

\author{
  \IEEEauthorblockN{
    Qianli Wang\textsuperscript{1},
    Huayong Wan\textsuperscript{2},
    Yufei Ning\textsuperscript{3},
    Junchao Wu\textsuperscript{4},
    Boyang Ma\textsuperscript{1},
    Lei Zhang\textsuperscript{5},
    Biwei Yan\textsuperscript{1},
    and Yue Zhang\textsuperscript{1,*}
  }
  \IEEEauthorblockA{
    \textsuperscript{1}School of Computer Science and Technology, Shandong University\\
    \textsuperscript{2}School of Computer Science and Technology, Huazhong University of Science and Technology\\
    \textsuperscript{3}Independent Researcher\\
    \textsuperscript{4}NLP\textsuperscript{2}CT Lab, University of Macau\\
    \textsuperscript{5}College of Intelligence and Computing, Tianjin University
  }
  \thanks{\textsuperscript{*}Corresponding author.}
}
\AddToHookNext{cmd/footnoterule/after}{
  \kern-3pt
  \hrule width 0.4\columnwidth height 0.4pt
  \kern2.6pt
}


\maketitle

\begin{abstract}
Agent Skills enable large language model (LLM) agents 
to reuse domain expertise, but distributing Skills 
exposes proprietary logic, while hosting entire Skills 
remotely increases seller-side computational costs. 
Our key insight is that a Skill's core functionalities 
directly realize its advertised capabilities and can 
be separated from auxiliary operations. We present 
\emph{SkillSplit}, a framework that automatically 
partitions existing Agent Skills to protect core 
functionalities while preserving local execution. 
\emph{SkillSplit} identifies core functionalities across 
natural-language instructions and executable scripts, 
derives service interfaces, and rewrites Skills to 
invoke protected operations on demand. Across eight 
task categories, two agent--model combinations, and 
four deployment settings, disabling core access 
eliminates all observed full-task completion gains 
and reduces aggregate subgoal scores by 39.6\%. 
With core access enabled, \emph{SkillSplit} retains 
98.5\% of the complete Skills' aggregate subgoal 
score while reducing seller-side CPU consumption 
in all evaluated comparisons.
\end{abstract}


\section{Introduction}
\label{sec:introduction}

Agent Skills are emerging as an important mechanism 
for extending the capabilities of large language model 
(LLM) agents~\cite{skillengineering,agentskillsoverview,
githubcopilotskills,alibabacloudskills}. By packaging 
domain expertise, procedural knowledge, and executable 
scripts into reusable capabilities, Agent Skills allow 
domain experts to transfer their expertise to 
general-purpose agents without developing specialized 
agent systems from scratch. The emergence of Skill 
marketplaces further enables developers to commercialize 
such expertise as reusable digital 
assets~\cite{mcpmarket,skillvaultterms,techneskillsterms,
aiagentmarketterms}.

However, the commercialization of Agent Skills introduces 
a fundamental security problem: \textit{how can sellers 
provide buyers with the ability to use their expertise 
without disclosing the expertise itself?}
Unlike conventional software that can be distributed 
without its source code, Agent Skills typically express 
their operational logic through human-readable instructions 
in \texttt{SKILL.md} and accompanying executable 
scripts~\cite{agentskills}. Once a complete Skill is 
delivered, an authorized buyer can directly inspect, 
copy, and modify these artifacts. The buyer may 
consequently reproduce the Skill's functionality, 
redistribute it without authorization, or continue using 
it after the original license expires. Such exposure 
threatens the intellectual property and commercial 
value of Agent Skills~\cite{skillmarker,skillcoder,
wipotradesecrets}. Although existing marketplaces 
explicitly prohibit unauthorized 
redistribution~\cite{clawhubAcceptableUsage}, such 
restrictions do not technically prevent buyers from 
extracting proprietary knowledge.

Existing protection mechanisms, however, have several 
limitations. Watermarking and fingerprinting approaches, 
such as SkillMarker and SkillCODER~\cite{skillmarker,skillcoder}, 
enable ownership verification and infringement attribution 
but do not prevent buyers from directly accessing and 
copying proprietary logic. Encryption-based approaches, 
such as Sealed Skills~\cite{sealed}, protect proprietary 
logic by restricting execution to a designated server. 
However, executing the entire Skill remotely introduces 
unnecessary server-side computational costs for operations 
that do not require protection and limits local execution. 
Remote invocation approaches, such as 
Skill-as-API~\cite{skillapi,skillapiimpl}, enable access 
to proprietary capabilities without disclosing their 
implementations, but leave open how to automatically 
partition existing Skills. Although traditional program 
partitioning techniques~\cite{privtrans,swift07,glamdring,privagic} 
provide mechanisms for separating sensitive components, 
they primarily operate on executable code and often rely 
on developer-provided security annotations. These assumptions 
do not readily apply to Agent Skills, whose proprietary 
logic may reside in natural-language instructions, 
executable scripts, or both. Consequently, existing 
approaches lack an automatic, fine-grained protection 
mechanism that simultaneously preserves logic confidentiality, 
local execution, and server-side efficiency.

\textbf{Our Insight.}
The commercial value of a Skill does not necessarily 
reside in its entire workflow, but is often concentrated 
in a subset of functionalities that directly realize 
its advertised capabilities. Moreover, an agent's 
dependence on a core functionality does not necessarily 
imply access to its underlying implementation. 
For example, an agent using a financial analysis 
Skill may need the number of qualifying stock 
holdings to generate a report, rather than the 
proprietary criteria used to classify individual 
assets. Generic operations, such as loading financial 
records and formatting reports, can still be performed 
locally. This observation suggests that protecting 
a Skill does not require protecting its entire 
workflow. Instead, selectively protecting its core 
functionalities can retain substantial functional 
value under the seller's control while preserving 
the buyer's ability to use the Skill.

Building on this insight, we propose \emph{SkillSplit}, 
a framework that automatically partitions existing, 
unannotated Agent Skills into protected server-side 
functionalities and locally executable workflows. 
\emph{SkillSplit} consists of three stages. First, 
it identifies core functionalities based on the 
capabilities advertised in the Skill description 
and semantically links them to their corresponding 
rules and implementations across natural-language 
instructions and executable scripts. Second, it 
determines operation boundaries and derives service 
interfaces based on downstream execution dependencies, 
retaining core implementations on the seller's server 
and exposing only the information required by the 
remaining workflow. Third, it enables on-demand 
execution through rewritten buyer-side instructions 
and scripts, allowing the buyer's agent to invoke 
protected functionalities while executing auxiliary 
operations locally.

We implement \emph{SkillSplit} and evaluate it using 
eight tasks covering all SkillsBench task 
categories~\cite{skillsbench}, two agent--model 
combinations, and four deployment settings. Our results 
show that disabling access to the core service reduces 
the number of successful full-task completions from 
four to zero and decreases the aggregate subgoal 
completion score by 39.6\%. With core access enabled, 
the partitioned Skills retain 98.5\% of the aggregate 
subgoal completion score achieved by the complete 
Skills, matching or exceeding their scores in 75\% 
of the agent--task comparisons. Furthermore, 
\emph{SkillSplit} reduces seller-side CPU consumption 
in all evaluated comparisons, including a 50.6\% 
reduction when achieving the same successful task 
outcome with Claude Code on the finance task.

In summary, this paper makes the following contributions:

\begin{itemize}

    \item \textbf{Problem and Insight.}
    We investigate the confidentiality problem of 
    commercial Agent Skills and identify the limitations 
    of existing ownership verification, whole-Skill 
    protection, and remote invocation mechanisms. 
    We observe that the functional value of a Skill 
    can be retained under the seller's control by 
    selectively protecting its core functionalities 
    rather than its entire workflow.

    \item \textbf{Design and Implementation.}
    We design and implement \emph{SkillSplit}, 
    an automatic Skill partitioning framework that 
    combines capability-guided core functionality 
    identification, cross-artifact semantic analysis, 
    and dependency-aware service interface derivation 
    to protect core implementations through on-demand 
    server-side execution.

    \item \textbf{Systematic Evaluation.}
    We evaluate \emph{SkillSplit} from three 
    perspectives: core functionality protection, 
    functionality preservation, and resource 
    consumption. Our results demonstrate that 
    selectively protecting core functionalities 
    can retain substantial functional value under 
    the seller's control while largely preserving 
    Skill utility and reducing seller-side 
    computational costs.

\end{itemize}

\section{Background}

\subsection{Skill-Driven LLM Agents}

Agent Skills encapsulate domain-specific knowledge and procedural 
guidance, enabling LLM agents to perform specialized tasks in 
accordance with expert practices~\cite{skillengineering,agentskills}. 
At its core, a Skill contains a \texttt{SKILL.md} file, whose 
\texttt{name} and \texttt{description} fields identify the Skill 
and specify its intended use, while its body provides detailed 
instructions for task execution~\cite{agentskills}. A Skill may 
also include supplementary resources, such as executable scripts, 
that agents can invoke during execution~\cite{agentskills,skillengineering}.

\begin{figure}[h]
  \centering
  \includegraphics[width=\columnwidth]{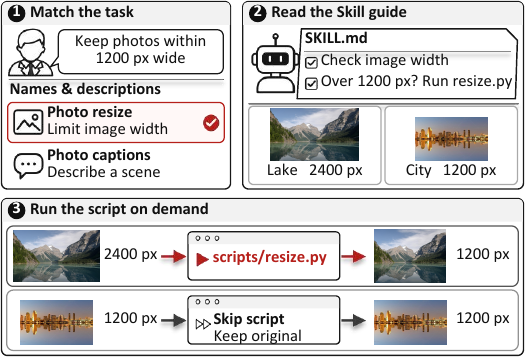}
  \caption{Skill selection and conditional script execution.}
  \label{fig:skill-workflow}
\end{figure}

The execution of tool-using agents is commonly characterized by 
the reasoning--action loop introduced by ReAct~\cite{react}, 
in which an agent iteratively reasons about the task, performs 
actions, and incorporates environmental feedback to determine 
subsequent steps. Within this loop, Skills provide task-specific 
knowledge and procedural guidance that inform the agent's 
decisions~\cite{skillengineering}. As illustrated in 
As illustrated in Fig.~\ref{fig:skill-workflow}, the agent selects the photo resizing Skill and invokes its script only for images that exceed the requested width.

\subsection{Skill Commercialization and Confidentiality}

By encapsulating domain expertise and specialized procedures, 
Agent Skills are emerging as reusable digital assets that can 
be independently developed, distributed, and monetized. 
Skill marketplaces, such as MCP Market, enable creators to 
publish, sell, and maintain their Skills, while allowing 
consumers to integrate purchased Skills into their agents~\cite{mcpmarket}. 
The commercial value of a Skill often resides in its 
proprietary instructions, domain knowledge, and implementation 
logic, making intellectual property protection and 
confidentiality important considerations in Skill distribution.

Existing platforms adopt different mechanisms to protect these 
assets, including ownership agreements, permission-based sharing, 
and remote execution. Skill Vault, for example, explicitly 
recognizes creators' ownership of published Skills~\cite{skillvaultterms}. 
Claude supports controlled Skill sharing with read-only access 
and revocable permissions~\cite{claudeskillsharing}. Alternatively, 
cloud-based execution platforms such as Apify allow agents to 
invoke remotely hosted programs and retrieve execution results 
without directly accessing their underlying 
implementations~\cite{apifyagents}. These mechanisms represent 
different approaches to controlling how proprietary capabilities 
are accessed, distributed, and executed.

\section{System Model and Threat Model}
\label{sec:threat-model}
\subsection{System Model}

\begin{figure}
    \centering
    \includegraphics[width=\columnwidth]{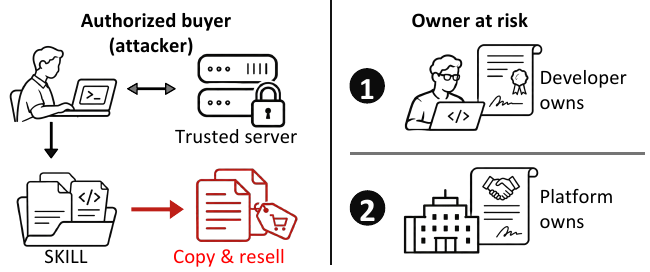}
    \caption{Threat model under two Skill ownership scenarios.}
    \label{fig:threat-model}
\end{figure}

We consider a commercial Skill ecosystem involving three 
entities: a Skill developer, a distribution platform, and 
a buyer. The developer encapsulates proprietary knowledge 
and task-specific procedures into a Skill, which the platform 
distributes to authorized buyers for execution within their 
local agents. We refer to the proprietary instructions, 
decision rules, and implementation logic that constitute 
the commercial value of a Skill as its \textit{core logic}.
Depending on the commercialization model, a Skill may expose 
its core logic through instructions in \texttt{SKILL.md}, 
executable scripts, or runtime interactions with remote services. 
As illustrated in Fig.~\ref{fig:threat-model}, we consider 
two commercialization models: (i) \textit{Developer-owned Skills.}
The developer retains ownership of the Skill and licenses 
its distribution through the platform. Unauthorized 
reproduction may undermine the developer's licensing revenue. (ii) \textit{Platform-owned Skills.}
The platform acquires ownership of the Skill from the 
developer and monetizes it through subsequent distribution. 
In this case, unauthorized reproduction primarily threatens 
the platform's commercial interests.

\subsection{Adversary Model.}
The adversary is an authorized buyer who seeks to extract 
the proprietary core logic of a purchased Skill and 
independently reproduce its functionality without continued 
authorization. Such reproduction may enable unauthorized 
reuse after license expiration, redistribution, or the 
development of competing services.
We assume that the adversary has full control over the 
local agent and its execution environment. Specifically, 
the adversary can inspect, copy, and modify locally delivered 
files, observe runtime execution and tool invocations, 
and interact with the Skill using chosen inputs. For Skills 
that invoke remote services, the adversary can also inspect 
client-side requests and responses. We assume that the 
platform's server is trusted and that the adversary cannot 
directly access server-side private implementations or 
compromise the server.

\subsection{Security Goal.}
Our goal is to preserve the utility of commercial Skills 
for authorized buyers while limiting the exposure of their 
proprietary core logic. Specifically, authorized agents 
should remain capable of completing legitimate tasks, while 
adversaries should be prevented, to the extent possible, 
from reconstructing functionally equivalent Skills through 
inspection of local artifacts, observation of runtime 
behavior, and permitted interactions with remote services, 
without continued access to the original authorized Skill 
or its protected services.

\section{DESIGN OF \emph{SkillSPLIT}}
\label{sec:method}

We introduce \emph{SkillSplit}, a method that partitions Agent 
Skills into server-side core operations and client-side non-core 
operations, protecting proprietary logic while preserving task 
functionality. We first discuss the limitations of existing 
protection mechanisms and our key insight, followed by an overview  of \emph{SkillSplit}. We then detail how it identifies core rules,  partitions and rewrites Skills, and enables authorized agents to  complete tasks through hybrid local and remote execution.

\subsection{Motivations and Ideas}
\label{sec:challenges-and-ideas}

Agent Skills fundamentally change how domain expertise is 
translated into executable workflows. Rather than relying 
solely on software developers to implement specialized 
procedures, domain experts can directly encode their knowledge 
in natural-language instructions and executable 
scripts~\cite{anthropic2025skills}. Consequently, the 
proprietary logic of a Skill may reside in its 
\texttt{SKILL.md}, associated scripts, or the semantic 
dependencies between them. Conventional program partitioning 
techniques, such as Swift~\cite{swift07}, primarily operate 
on code and data based on developer-supplied security 
annotations. However, code-level partitioning alone is 
insufficient for protecting Agent Skills. Consider a financial 
Skill that classifies stock holdings according to proprietary 
criteria and generates a statistical report. Moving the 
classification function to a remote server does not protect 
these criteria if they remain embedded in the Skill 
instructions. Conversely, simply removing such instructions 
may disrupt the agent's ability to complete the task. 
Protecting Agent Skills therefore requires partitioning both 
proprietary knowledge and its associated execution logic 
without compromising task functionality.
\begin{table}[h]
\centering
\caption{Comparison of Skill protection approaches. \textbf{Rule Confid.} indicates whether the approach keeps core operations hidden from buyers who inspect the delivered files.
\textbf{Local Exec.} indicates whether the buyer's agent can execute task steps locally.
\textbf{Cross-artifact Analysis} indicates whether the approach links core rules in the Skill instructions to their implementations in scripts.
\textbf{Auto Partition} indicates whether the approach automatically determines which parts of an existing Skill the seller retains and which parts the buyer receives.}
\label{tab:protection-comparison}
\footnotesize
\setlength{\tabcolsep}{6pt}
\renewcommand{\arraystretch}{1.2}
\begin{tabular}{lcccc@{}}
\toprule
\textbf{Approach} &
\shortstack{\textbf{Rule}\\\textbf{Confid.}} &
\shortstack{\textbf{Local}\\\textbf{Exec.}} &
\shortstack{\textbf{Cross-artifact}\\\textbf{Analysis}} &
\shortstack{\textbf{Auto}\\\textbf{Partition}} \\
\midrule
SkillMarker~\cite{skillmarker}
& \xmark & \cmark & \xmark & \xmark \\
Sealed Skills~\cite{sealed}
& \cmark & \xmark & \xmark & \xmark \\
Skill-as-API~\cite{skillapi}
& \cmark & \cmark & \xmark & \xmark \\

 \rowcolor{green!10}
\textbf{\emph{SkillSplit}}
& \cmark & \cmark & \cmark & \cmark \\
\bottomrule
\end{tabular}

\vspace{2pt}
\begin{minipage}{\columnwidth}
\scriptsize
\cmark: Supported; \xmark: Not supported or not addressed.
\end{minipage}
\end{table}

In both commercial scenarios described in Section~\ref{sec:threat-model}, our goal is to enable an authorized buyer's agent to complete the original task using a paid Skill while preventing the buyer from directly reading or copying the owner's core rules. We also aim to control server-side resource use and request latency when multiple buyers use the Skill concurrently. As summarized in Table~\ref{tab:protection-comparison}, 
existing approaches address different aspects of Skill 
protection. SkillMarker~\cite{skillmarker} embeds a watermark in the Skill instructions before delivery, allowing the owner to verify ownership of a suspected copy and trace a leak. Buyers can still read and copy any core rules delivered with the instructions. Sealed Skills~\cite{sealed} protects the Skill during delivery by allowing only a designated service provider to decrypt it. Encryption alone, however, does not reduce the server's execution load or shorten request latency. Skill-as-API~\cite{skillapi} allows callers to invoke a Skill remotely while its implementation remains on the owner's server. However, it leaves open how to identify which core functions must remain on the server and which non-core functions can safely be delegated to the buyer for local execution. Therefore, the main challenge is to determine automatically where to draw this boundary within a Skill.


\begin{tcolorbox}[
    breakable,
    colback=green!5,
    colframe=black!65,
    boxrule=0.6pt,
    arc=1pt,
    left=5pt,
    right=5pt,
    top=5pt,
    bottom=5pt,
    boxsep=1pt
]
\textbf{Core Idea:}
Our key insight is that the value of a Skill is often concentrated in a subset of functionalities that directly realize its advertised capabilities, rather than in its entire workflow. These core functionalities can be separated from auxiliary operations and protected through server-side execution without compromising the usability of the Skill. Building on this insight, we propose \emph{SkillSplit}, which automatically identifies core functionalities by semantically linking the Skill description to its natural-language instructions and executable scripts, and selectively migrates their implementations to the seller's server. \emph{SkillSplit} further rewrites the client-side instructions and scripts to invoke these protected functionalities on demand while keeping the remaining workflow local.
\end{tcolorbox}

\subsection{Overview}
\label{sec:method-overview}

\begin{figure*}[h]
  \centerline{\includegraphics[width=\textwidth]{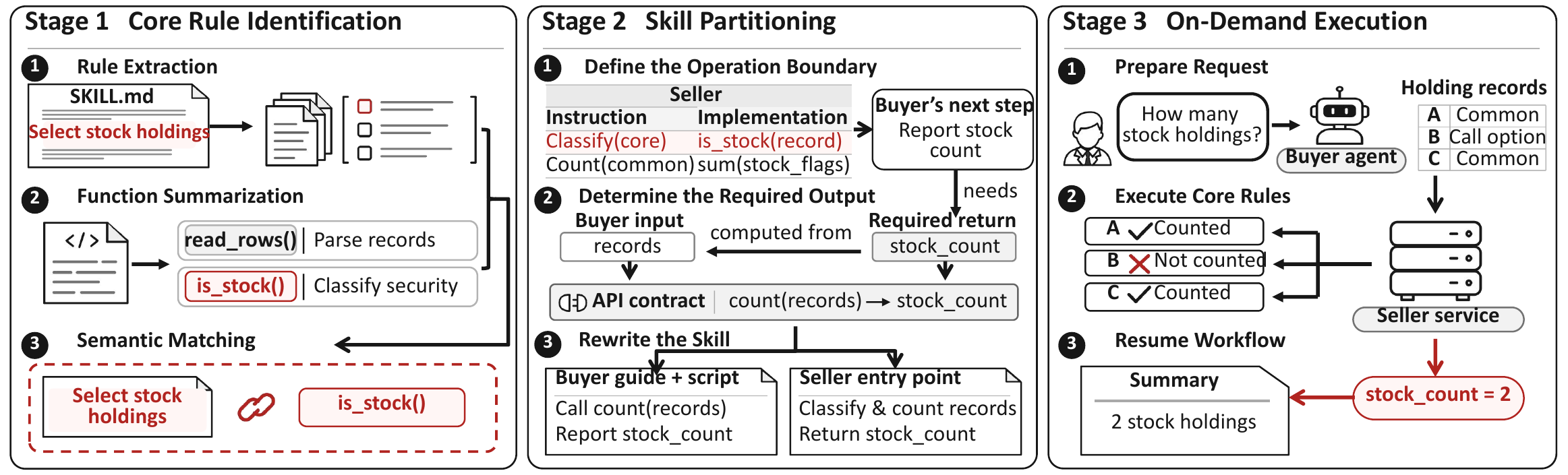}}
  \caption{Overview of \emph{SkillSplit}. \emph{SkillSplit} identifies core functions in the instructions and scripts, partitions the Skill to keep those functions on the seller's server, and enables the buyer's agent to invoke the protected operations on demand.}
  \label{fig:skillsplit-overview}
\end{figure*}

We designed \emph{SkillSplit} to partition existing, unannotated Skills. The buyer's agent retains the original workflow, while the seller retains the proprietary rules and provides a service that the agent calls only when it needs to perform a core operation. As shown in Fig.~\ref{fig:skillsplit-overview}, the first two stages take place before delivery and the third runs at use time.

\begin{enumerate}
    \item \textbf{Core Rule Identification (\S\ref{core-rule-identify}).} \emph{SkillSplit} takes as input a list of core operations 
extracted by an LLM from \texttt{SKILL.md}. For each operation, 
it derives search cues capturing the input data, required 
logic, and expected output, and retrieves candidate code 
fragments from an index organized by data field and operation 
type. It then verifies their semantic consistency with the 
specified operation and records each verified mapping between 
the operation and its implementing function, along with their 
respective locations, in a list of core rules.

    \item \textbf{Skill Partitioning (\S\ref{skillpartitioning}).} Using the original Skill and the list of core rules, \emph{SkillSplit} works backward from the information the buyer's agent needs in subsequent steps to determine the interface inputs and return values. This stage produces a seller-side service that encapsulates the core operations and their implementations, along with a buyer-side Skill package containing the rewritten SKILL.md and scripts.

    \item \textbf{On-Demand Execution (\S\ref{ondemandexe}).} Given a user task and the buyer-side Skill package, the buyer's agent runs the workflow locally. When it reaches a core operation, it sends the required inputs to the seller's service. The service performs the operation and returns the result, which the agent uses to continue the local workflow and produce the task deliverables.
\end{enumerate}

\subsection{Detailed Design of \emph{SkillSplit}}
\label{sec:skillsplit-detailed-design}

\emph{SkillSplit} partitions a Skill at the level of individual callable operations. We assume that the seller's service is trusted and that the buyer permits transmission of the agreed-upon inputs. The protection goal is to keep the core operations themselves out of the files delivered to the buyer.

\subsubsection{\textbf{\textit{Core Rule Identification}}}
\label{core-rule-identify}

The key challenge in protecting a Skill is determining 
which functionalities should be retained by the seller. 
A Skill typically consists of both operations that realize 
its advertised capabilities and auxiliary operations that 
support their execution. Protecting the entire workflow 
would unnecessarily restrict the buyer's ability to use 
the Skill locally. Our insight is that the advertised 
capabilities of a Skill provide a semantic anchor for 
identifying its core functionalities.

\begin{center}
\fbox{
\begin{minipage}{
    \dimexpr\columnwidth-2\fboxsep-2\fboxrule\relax}
\textbf{Definition (Core Functionality).}
Given a Skill, a core functionality is an operation 
or a set of operations that directly realizes one or 
more capabilities advertised in its description, 
rather than merely facilitating their execution 
through generic supporting operations.
\end{minipage}
}
\end{center}

For example, a Skill that advertises the capability 
of analyzing stock holdings may contain operations 
for reading spreadsheet files, classifying financial 
assets, calculating portfolio statistics, and formatting 
reports. While asset classification and portfolio-specific 
calculations directly realize the advertised analytical 
capabilities, generic file loading and report formatting 
merely support their execution.
Based on this definition, \emph{SkillSplit} identifies 
core functionalities through semantic alignment between 
the advertised capabilities of a Skill and the operations 
specified in its instructions and scripts. It then 
locates the corresponding rules and implementations, 
producing an inventory that guides subsequent Skill 
partitioning. \looseness=-1

\textbf{Step 1: Core Functionality Identification.} 
\emph{SkillSplit} first extracts the advertised 
capabilities of a Skill from its description in 
\texttt{SKILL.md}. Rather than treating the description 
as a single textual query, \emph{SkillSplit} uses an 
LLM to decompose it into individual capabilities, 
each describing a specific task that the Skill 
claims to perform.
For each capability, the LLM extracts three types 
of information: (i) the target data or objects on 
which the capability operates, (ii) the expected 
transformation, analysis, or decision, and (iii) 
the intended outcome. These elements characterize 
what the Skill provides to its users without 
requiring knowledge of its underlying implementation.
For example, given a Skill description advertising 
the capability of identifying stock holdings and 
summarizing portfolio composition, \emph{SkillSplit} 
extracts asset classification and portfolio 
summarization as two advertised capabilities. 
These capabilities serve as semantic references 
for subsequent core functionality identification.

Given the extracted capabilities, \emph{SkillSplit} 
examines the operations specified in \texttt{SKILL.md} 
to determine which directly realize these capabilities.
The program first divides the document into fragments 
corresponding to paragraphs, list items, table rows, 
and code examples, retaining their file paths and 
line numbers. The LLM then examines these fragments 
against each advertised capability based on two 
criteria:

\begin{itemize}
    \item \textbf{Semantic Alignment.}
    Whether an operation is semantically associated 
    with an advertised capability in terms of the 
    target data, processing behavior, and intended 
    outcome.

    \item \textbf{Functional Contribution.}
    Whether the operation directly determines the 
    capability-specific outcome, rather than merely 
    providing generic support for its execution.
\end{itemize}

Semantic alignment alone is insufficient to identify 
a core functionality. For example, both reading 
portfolio records and classifying financial assets 
are associated with portfolio analysis. However, 
only the latter directly determines the analytical 
outcome associated with asset classification.
For each identified core functionality, the LLM 
extracts the corresponding rules or operation 
descriptions from the documentation. If a functionality 
spans multiple fragments, these fragments are grouped 
into a single entry. Each entry records its associated 
capability, target data, processing behavior, expected 
output, and source locations.
When the documentation specifies an advertised 
capability but does not explain how it is realized, 
\emph{SkillSplit} constructs an operation entry 
using the available capability information and marks 
it as ``to be located''. This allows the subsequent 
matching process to identify core functionalities 
whose implementations reside primarily in executable 
scripts.

\textbf{Step 2: Function Summarization.}
To locate the implementations of identified core 
functionalities, \emph{SkillSplit} constructs 
structured and searchable summaries of the functions 
in the accompanying scripts.
The program identifies function boundaries according 
to the syntax of each scripting language and records 
each function's name, signature, and source location. 
It then extracts two types of information from the 
function body: (i) the parameters and data fields 
that the function reads or processes, and (ii) the 
operations performed on these data.
Operations such as comparison, filtering, aggregation, 
and sorting are identified through syntactic constructs 
and known library calls. Each extracted fact is linked 
to its supporting code fragment, while unresolved 
function calls are recorded for subsequent analysis.
\emph{SkillSplit} organizes these summaries into an 
index based on data fields and operation types. 
The documentation analysis and script analysis share 
the same behavioral labels, enabling the retrieval 
of relevant implementations even when the documentation 
does not explicitly reference their function names. 
Each function summary is constructed once and reused 
across multiple capability-related operation entries.

\textbf{Step 3: Semantic Matching.}
\emph{SkillSplit} maps each identified core 
functionality to its concrete implementation through 
candidate retrieval and semantic verification.
For an operation entry $r$ and a code fragment $h$ 
referenced by a function summary, we define three 
binary indicators. The indicator $d_r(h)$ denotes 
whether the fragment processes the target data, 
$a_r(h)$ denotes whether it contains the specified 
processing behavior, and $e_r(h)$ denotes whether 
the documentation explicitly references the function 
containing the fragment.
\emph{SkillSplit} retains fragments for which at 
least one indicator is positive and ranks them in 
descending lexicographic order using the priority 
vector:

\begin{equation}
    \pi_r(h)=
    \bigl(d_r(h)a_r(h),\,e_r(h),\,a_r(h),\,d_r(h)\bigr).
    \label{eq:skillsplit-priority}
\end{equation}

This priority vector favors fragments that match 
both the target data and processing behavior, 
followed by explicit function references, behavior 
matches, and data matches. After removing duplicate 
fragments, \emph{SkillSplit} selects up to $K$ 
candidates for each operation entry.

The LLM then examines the retrieved source code 
to determine whether the candidate implementations 
realize the functionality associated with the 
advertised capability. Specifically, it traces the 
processing of target data, conditional decisions, 
calculations, function calls, and the use of returned 
values. This verification distinguishes code that 
implements the core functionality from code that 
merely supports its execution.
For example, consider a core functionality that 
identifies stock holdings. A candidate function 
\texttt{is\_stock()} returns a Boolean indicating 
whether a financial asset is a stock. If its caller 
uses this Boolean to select qualifying holdings, 
both the classification function and the associated 
filtering logic contribute to realizing the advertised 
capability. In contrast, the function that loads 
the holdings from a spreadsheet is treated as an 
auxiliary operation rather than part of the core 
functionality.

Finally, \emph{SkillSplit} constructs a core rule 
inventory. Each entry records the associated 
advertised capability, the identified core 
functionality, and its supporting documentation 
or script locations. For functionalities implemented 
directly through natural-language instructions, 
the inventory retains the corresponding rule passages. 
For script-based functionalities, it records the 
implementing functions and relevant code fragments. 
Entries with insufficient evidence are marked as 
unresolved for further review.
The resulting inventory establishes a semantic 
mapping from advertised capabilities to their 
underlying rules and implementations, providing 
the basis for subsequent Skill partitioning.

\begin{algorithm}[t]
\caption{Capability-Guided Core Rule Identification}
\label{alg:skillsplit-identify}
\small
\raggedright

\textbf{Require:} Skill description $D$, instruction 
document $M$, function index $I$, candidate limit $K$.
\par
\textbf{Ensure:} Core rule inventory $\mathcal{R}$.
\par

\begin{list}{\arabic{enumi}:}{%
    \usecounter{enumi}%
    \setlength{\leftmargin}{2em}%
    \setlength{\labelwidth}{1.5em}%
    \setlength{\labelsep}{0.5em}%
    \setlength{\itemsep}{0pt}%
    \setlength{\parsep}{0pt}%
    \setlength{\topsep}{3pt}}

    \item $\mathcal{R} \gets \emptyset$

    \item $A \gets \mathsf{ExtractCapabilities}(D)$

    \item $C \gets \mathsf{IdentifyCoreOperations}(M,A)$

    \item \textbf{for each} $r \in C$ \textbf{do}

    \item \hspace*{1em}
    $H \gets \mathsf{MatchAny}
    (I,r.\mathit{data},r.\mathit{behavior},
    r.\mathit{funcRefs})$

    \item \hspace*{1em}
    $H \gets \mathsf{TopDistinct}_{K}(H,\pi_r)$

    \item \hspace*{1em}
    $T \gets \mathsf{LLMTrace}(r,H)$

    \item \hspace*{1em}
    \textbf{if} $\mathsf{Explains}(T,r.\mathit{output})$
    \par\hspace*{2em}
    $\land\ \mathsf{Realizes}(T,r.\mathit{capability})$
    \textbf{then}

    \item \hspace*{2em}
    $m \gets \mathsf{Matched}
    (T.\mathit{funcs},T.\mathit{ruleLines},
    T.\mathit{callerLines})$

    \item \hspace*{1em}
    \textbf{else if} $\mathsf{CompleteTextRule}(r)$
    \par\hspace*{2em}
    $\land\ \mathsf{DirectsTextOnly}(r)$
    \textbf{then}

    \item \hspace*{2em}
    $m \gets \mathsf{TextOnly}(r.\mathit{docLocs})$

    \item \hspace*{1em}
    \textbf{else}

    \item \hspace*{2em}
    $m \gets \mathsf{Unresolved}
    (T.\mathit{partialEvidence},T.\mathit{missingLinks})$

    \item \hspace*{1em}
    \textbf{end if}

    \item \hspace*{1em}
    $\mathcal{R}.\mathsf{insert}
    ((r.\mathit{capability},r,m))$

    \item \textbf{end for}

    \item \textbf{return} $\mathcal{R}$

\end{list}
\end{algorithm}

\subsubsection{\textbf{\textit{Skill Partitioning}}}
\label{skillpartitioning}

Given the original Skill and the core rule inventory,
\emph{SkillSplit} partitions the Skill into a buyer-side
workflow and a seller-side service. The key challenge
is to protect the identified core functionalities
without restricting the buyer's ability to complete
tasks locally. Rather than simply exposing core
functions as remote APIs, \emph{SkillSplit} determines
their execution boundaries and derives service
interfaces that expose only the information required
by the remaining workflow.

\textbf{Step 1: Define the Operation Boundary.}
For each identified core functionality, \emph{SkillSplit}
collects the corresponding instructions, implementing
functions, and referenced rule files. It traces function
calls and resource references to identify the code,
configurations, and runtime dependencies required for
its execution. Core functionalities and their required
dependencies are retained on the server, while auxiliary
operations remain on the buyer's side whenever possible.
Generic utilities can be shared by both sides if they
contain no protected logic.

The operation boundary does not necessarily coincide
with an individual function boundary. \emph{SkillSplit}
examines the data and control dependencies between
the core functionality and its surrounding operations.
It groups consecutive operations into a single remote
invocation when their separation would unnecessarily
expose intermediate results or protected logic.
The boundary terminates when subsequent execution
requires new local data, user interaction, or a
decision that must be made by the buyer.
For example, if a core classification function returns
a label for each financial asset but the buyer only
requires the number of stock holdings, classification
and counting are grouped into a single server-side
operation, avoiding the disclosure of individual labels.

\textbf{Step 2: Determine the Required Output.}
Given the operation boundary, \emph{SkillSplit} derives
the request parameters and response fields of the
service interface. Its objective is to preserve task
functionality while minimizing the information exposed
across the buyer--seller boundary.
\emph{SkillSplit} analyzes the downstream data and
control dependencies throughout the remaining buyer-side
workflow. It identifies the values required by subsequent
calculations, decisions, and deliverable generation as
candidate response fields.
Let $b$ denote a fixed buyer-side context, $v$ an
internal result of the seller's computation, and
$N(b,v)$ the information and decisions required by
the remaining buyer-side workflow. Let $P_b(v)$
denote the public response under the corresponding
request context. An ideal interface satisfies two
properties:

\begin{itemize}
    \item \textbf{Functional Sufficiency.}
    Internal results that require different downstream
    behavior must produce distinguishable responses:
    \begin{equation}
        N(b,v_1) \ne N(b,v_2)
        \Longrightarrow
        P_b(v_1) \ne P_b(v_2).
        \label{eq:skillsplit-interface}
    \end{equation}

    \item \textbf{Information Minimization.}
    Internal differences irrelevant to downstream
    execution should not be exposed:
    \begin{equation}
        N(b,v_1) = N(b,v_2)
        \Longrightarrow
        P_b(v_1) = P_b(v_2).
        \label{eq:skillsplit-minimization}
    \end{equation}
\end{itemize}

These properties characterize an ideal interface that
preserves task-relevant distinctions while concealing
unnecessary internal differences. \emph{SkillSplit}
uses them as interface design criteria rather than
exhaustively verifying them over all possible states.
Specifically, a response field is retained only if
it is required by a downstream operation and cannot
be derived from the information already available
to the buyer. If deriving the required value itself
involves protected logic, the computation remains
on the server and only its result is returned.
Consider the stock holdings example in
Fig.~\ref{fig:skillsplit-overview}. If the buyer only
needs the number of stock holdings, returning individual
asset classifications would expose unnecessary
information. Instead, the seller performs classification
and counting internally and returns only
\texttt{stock\_count}. Different classification results
that yield the same count produce the same response.
\emph{SkillSplit} then works backward from the response
fields through the server-side computation to identify
the required inputs. Values that must be supplied by
the buyer become request parameters, whereas proprietary
rules, configurations, and internally derivable values
remain on the server. In the above example, the
interface accepts \texttt{records} and returns
\texttt{stock\_count}.
This design reduces direct information exposure but
does not preclude inference through repeated black-box
queries.

\textbf{Step 3: Skill Rewriting.}
Based on the operation boundaries and derived
interfaces, \emph{SkillSplit} generates a buyer-side
Skill package and a seller-side service.
On the buyer's side, \emph{SkillSplit} rewrites
\texttt{SKILL.md} by replacing protected rules with
instructions specifying when to invoke the service,
how to construct its inputs, and how to use the
returned results. Formulas, decision tables, and
examples that reveal the protected implementation
are excluded from the buyer-side package.

For executable scripts, \emph{SkillSplit} generates
proxies to invoke the remote operations. When the
derived interface matches the original function
signature, the implementation is directly replaced
with a proxy. Otherwise, the associated call sites
and dependent operations are rewritten to accommodate
the new interface. On the seller's side, \emph{SkillSplit} packages the
core functionalities, their runtime dependencies,
and the corresponding service entry points. Each
entry point executes the protected operations and
returns only the specified response fields.
\emph{SkillSplit} validates the resulting partition
from three perspectives: (i) \textit{Protection},
by examining the buyer-side files against the core
rule inventory for residual protected logic;
(ii) \textit{Dependency Completeness}, by checking
server-side runtime dependencies and unresolved
client-side references; and (iii) \textit{Functional
Preservation}, by testing the service interfaces
and evaluating task completion using the partitioned
Skill. The resulting partition retains the core functionalities
on the seller's server while preserving the buyer's
local workflow.

\subsubsection{\textbf{\textit{On-Demand Execution}}}
\label{ondemandexe}

Given the partitioned Skill and the derived service
interfaces, \emph{SkillSplit} enables the buyer's agent
to invoke protected core functionalities on demand
while retaining control of the overall workflow.
Each invocation follows the operation boundary and
interface established during Skill partitioning,
limiting the information exchanged between the
buyer and the seller.

\textbf{Step 1: Prepare Request.}
The buyer's agent follows the rewritten
\texttt{SKILL.md} and scripts locally until it
encounters an operation requiring a protected
core functionality. Following the derived interface,
the agent extracts the required inputs from its
local task data and passes them to the proxy script.
The proxy constructs the request and invokes the
corresponding service entry point. Task data and
workflow states not required by the interface
remain on the buyer's side.

\textbf{Step 2: Execute Core Rules.}
Upon receiving the request, the seller's service
locates the corresponding entry point and validates
the required input fields and their formats.
It then executes the protected operations using
the retained core rules, scripts, and runtime
dependencies. Rather than returning the complete
internal computation results, the service exposes
only the response fields specified by the derived
interface. For example, in
Fig.~\ref{fig:skillsplit-overview}, the seller returns
\texttt{stock\_count} without directly exposing
individual classification results or the underlying
classification rules. If execution fails, the service
returns the corresponding error status.

\begin{figure}[h]
    \centering
    \includegraphics[width=0.8\columnwidth]
    {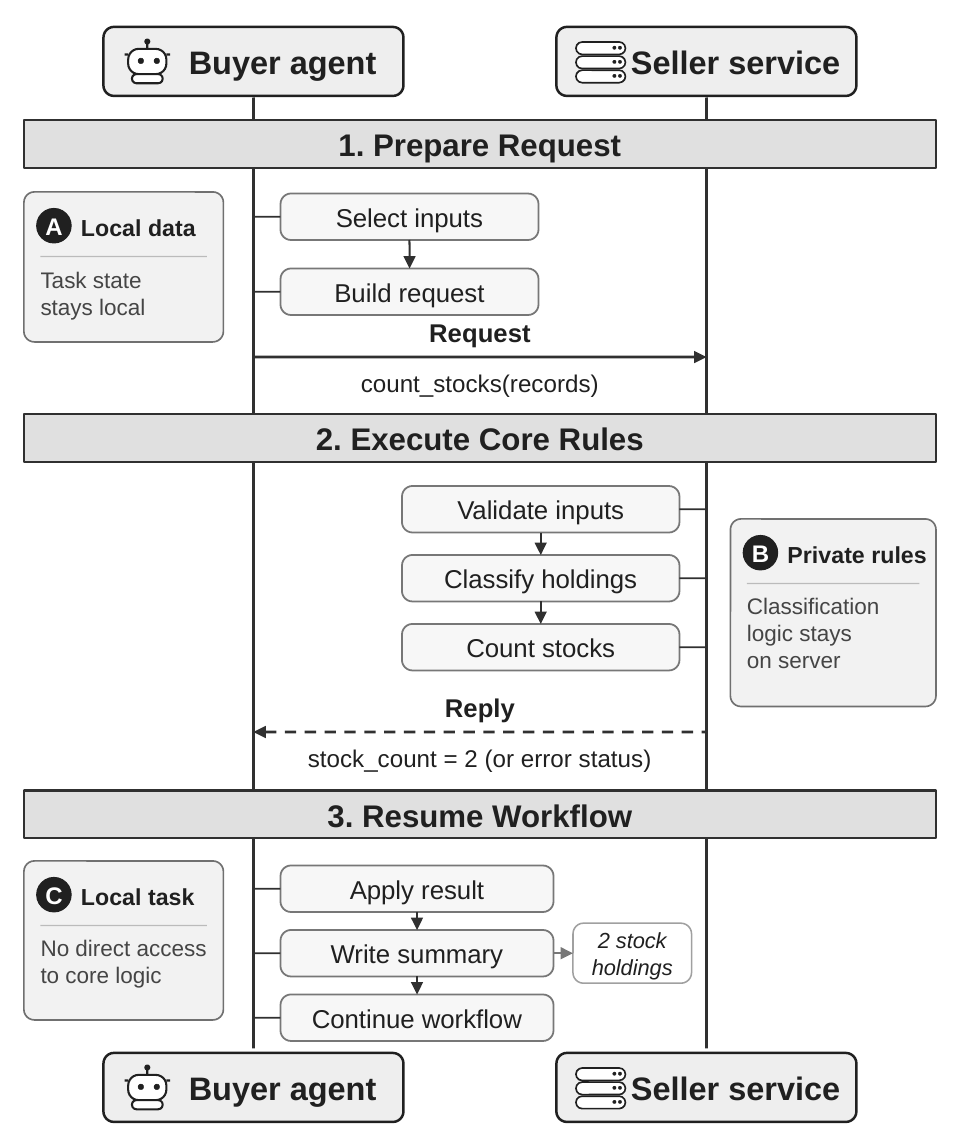}
    \caption{On-demand execution of a protected core
    operation through the derived service interface.}
    \label{fig:skillsplit-call}
\end{figure}

\textbf{Step 3: Resume Workflow.}
The proxy parses the service response and returns
the result or error status to the rewritten workflow.
The buyer's agent uses the returned result to
continue local execution or handles errors according
to the interface specification. Whenever another
protected operation is required, the agent repeats
the above procedure. As illustrated in
Fig.~\ref{fig:skillsplit-call}, this execution model
allows the buyer to complete the overall task
without directly accessing the implementations
of the protected core functionalities.

\begin{figure}[h]
    \centering
    \includegraphics[width=\columnwidth]{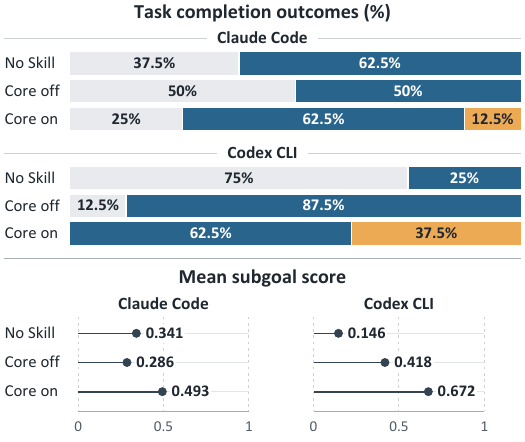}
    \caption{Task completion outcomes and mean subgoal scores by agent and deployment. Each bar shows the percentage of tasks with zero subgoal progress (\rqoneswatch{zerogray}), partial progress
    (\rqoneswatch{partialblue}), or full task completion
    (\rqoneswatch{fullorange}). Dots mark the mean subgoal score across all tasks.}
    \label{tab:ss-rq1}
\end{figure}

\section{Evaluation}
\label{sec:evaluation}
We evaluate \emph{SkillSplit} across all eight task 
categories in SkillsBench. Each Skill is evaluated 
on its associated tasks in Docker using Codex 
CLI~\cite{openai2025codex} with GPT-6 
Sol~\cite{openai2026gpt6sol} and Claude 
Code~\cite{anthropic2025claudecode} with Claude 
Sonnet 5~\cite{anthropic2026sonnet5}. We consider 
four deployment settings: (i) no Skill, 
(ii) partitioned Skill with the core service disabled, 
(iii) partitioned Skill with the core service enabled, 
and (iv) complete Skill on the seller's server. 
All settings use identical task inputs, agent and 
model versions, base Docker images, and time limits.

We adopt two metrics: the official task completion 
score and a subgoal completion score, defined as 
the fraction of verifiable task subgoals satisfied 
by the submitted output. The latter captures partial 
progress beyond the official score. We investigate 
three research questions:

\begin{itemize}

    \item \textbf{RQ1 (Protection of Core Functionality): 
    How effectively does \emph{SkillSplit} protect 
    core functionality?}
    We compare task and subgoal scores across 
    core-enabled, core-disabled, and no-Skill 
    deployments to assess the buyer's dependence 
    on protected core operations.

    \item \textbf{RQ2 (Task Completion after Partitioning): 
    How well does the partitioned Skill preserve 
    task performance?}
    We compare the core-enabled deployment against 
    the complete Skill and no-Skill baselines. 
    We further compare cumulative input and output 
    token consumption between the core-enabled 
    and complete Skill deployments.

    \item \textbf{RQ3 (Seller Resource Cost): 
    How does on-demand execution affect the seller's 
    resource cost?}
    We measure CPU time, peak memory, peak memory 
    increase, and block device reads and writes, 
    comparing on-demand core execution against 
    complete Skill execution on the seller's server.

\end{itemize}

\subsection{Experimental Setup}
\label{sec:ss-setup}

We evaluate \emph{SkillSplit} in four sets of controlled experiments. We select one task and its accompanying Skill from each of all SkillsBench task categories. Table~\ref{tab:ss-task-subgoals} summarizes the evaluation subgoals by task category. Table~\ref{tab:ss-network-subgoals} defines the 37 subgoals for the network task and groups them into eight categories. We run each task in Docker using both Codex CLI with GPT-6 Sol and Claude Code with Claude Sonnet 5.
First, to assess how well the split protects the Skill's core functionality, we give the buyer identical documentation and scripts in both conditions and vary only whether the seller's core service is enabled. We measure how many task requirements the buyer's agent can meet on its own when the service is disabled.
Second, we assess capability retention by comparing the core-enabled buyer with the same agent and model running the full Skill on the seller's server under identical task inputs, base images, and run settings. 
Third, we measure resource use on the seller's side during the core operations in the first deployment and over the full agent run in the second. We record CPU time in CPU-seconds, peak memory usage during execution, the difference between that peak and the pre-run memory baseline, and the amounts of data read from and written to block devices.
Finally, we assess the benefit of the core-enabled Skill by comparing it with the same agent performing the same task without a Skill. 
We use two metrics to assess task performance. The official SkillsBench score measures overall task completion, while our subgoal completion score captures partial progress as the fraction of a task's subgoals that the agent achieves. We also record the total number of tokens the agent uses in each run.

\begin{table}[h]
\centering
\caption{Evaluation subgoals by SkillsBench task category. We group 37 subgoals in the Network category into eight subcategories.}
\label{tab:ss-task-subgoals}
\fontsize{7.5pt}{8.4pt}\selectfont
\begin{tblr}{
  width = \columnwidth,
  colspec = {Q[c,m,wd=5.4em] X[3,l,m] X[7,l,m]},
  colsep = 2pt,
  rowsep = 0.35pt,
  stretch = 0.95,
  column{1} = {leftsep=0pt},
  column{3} = {rightsep=0pt},
  row{1} = {font=\bfseries, abovesep=1pt, belowsep=1pt},
  hline{1,Z} = {0.8pt},
  hline{2} = {0.4pt},
  hline{5,8,16,19,22,24,27} = {0.3pt}
}
Category & Subgoal & Definition \\

\SetCell[r=3]{c,m} Industry
  & State labeling       & Assign valid state labels to the relevant observations. \\
  & Object localization  & Represent the regions occupied by the objects of interest. \\
  & Prediction quality   & Compare predicted states and regions with reference observations. \\

\SetCell[r=3]{c,m} Software
  & Report completeness  & Report the required fields and account for the full workload. \\
  & Per-input results    & Check individual outputs and reconcile them with the reported totals. \\
  & System behavior      & Verify aggregate performance and the final system state. \\

\SetCell[r=8]{c,m} Network
  & Protocol distribution & Summarize how traffic is distributed across protocols. \\
  & Traffic rates         & Characterize traffic volume over time. \\
  & Packet sizes          & Summarize traffic volume in bytes and the distribution of packet sizes. \\
  & Endpoint diversity    & Measure how broadly traffic is distributed across addresses and ports. \\
  & Graph topology        & Describe connectivity among communicating hosts. \\
  & Timing and roles      & Characterize packet timing and distinguish host traffic roles. \\
  & Flow composition      & Summarize flows by protocol and direction. \\
  & Threat assessment     & Identify traffic patterns that indicate suspicious activity. \\

\SetCell[r=3]{c,m} Media
  & Deliverables          & Provide usable media and the requested edit report. \\
  & Segment detection     & Identify the segments that meet the editing criteria. \\
  & Edit consistency      & Verify that the output reflects the reported edits. \\

\SetCell[r=3]{c,m} Mathematics
  & Solution structure    & Specify the solution and reconcile its component values with the total. \\
  & Feasibility           & Verify that the solution satisfies the problem constraints. \\
  & Solution quality      & Compare the achieved objective value with a reference optimum. \\

\SetCell[r=2]{c,m} Office
  & Answer accuracy       & Retrieve the correct records for each information request. \\
  & Resource reporting    & Report resource use in the required format and within the stated bounds. \\

\SetCell[r=3]{c,m} Natural science
  & Data coverage         & Report measurements for the required samples within plausible ranges. \\
  & Primary estimate      & Assess the primary measurement against reference observations. \\
  & Related estimates     & Assess related measurements for accuracy and physical consistency. \\

\SetCell[r=4]{c,m} Finance
  & Asset valuation       & Determine the aggregate value of the assets in scope. \\
  & Position count        & Count holdings that meet the stated criteria. \\
  & Portfolio changes     & Rank holdings by changes in value across reporting periods. \\
  & Holder ranking        & Rank investors by the value of their positions in a given asset. \\
\end{tblr}
\end{table}


\begin{table}[h]
\centering
\caption{Definitions of the 37 Network subgoals. Each contributes \(1/37\) to the score when met.}
\label{tab:ss-network-subgoals}
\footnotesize

\begin{tblr}{
  width = \columnwidth,
  colspec = {Q[c,m,wd=4.8em] X[5,l,m] X[8.5,l,m]},
  colsep = 1.8pt,
  rowsep = 0.25pt,
  stretch = 0.94,
  column{1} = {leftsep=0pt},
  column{3} = {rightsep=0pt},
  row{1} = {font=\bfseries, abovesep=1pt, belowsep=1pt},
  hline{1,Z} = {0.8pt},
  hline{2} = {0.45pt},
  hline{7,11,15,21,26,31,35} = {0.3pt}
}
Group & Subgoal & Definition \\

\SetCell[r=5]{c,m} Protocol counts
  & TCP packets         & Number of packets carrying TCP. \\
  & ICMP packets        & Number of packets carrying ICMP. \\
  & ARP packets         & Number of packets carrying ARP. \\
  & IP packets          & Number of packets with an IP layer. \\
  & UDP packets         & Number of packets carrying UDP. \\

\SetCell[r=4]{c,m} Traffic rates
  & Capture duration    & Time from first to last packet. \\
  & Mean packet rate    & Mean packet count per minute. \\
  & Peak packet rate    & Highest packet count per minute. \\
  & Minimum packet rate & Lowest packet count per minute. \\

\SetCell[r=4]{c,m} Packet sizes
  & Total bytes         & Total bytes across all packets. \\
  & Mean packet size    & Mean packet size in bytes. \\
  & Minimum packet size & Smallest packet size in bytes. \\
  & Maximum packet size & Largest packet size in bytes. \\

\SetCell[r=6]{c,m} Diversity
  & Destination port entropy   & Entropy of destination port frequencies. \\
  & Source port entropy        & Entropy of source port frequencies. \\
  & Source IP entropy          & Entropy of source IP frequencies. \\
  & Destination IP entropy     & Entropy of destination IP frequencies. \\
  & Distinct destination ports & Number of unique destination ports. \\
  & Distinct source ports      & Number of unique source ports. \\

\SetCell[r=5]{c,m} Graph topology
  & Nodes              & Number of distinct IP addresses. \\
  & Directed edges     & Number of distinct ordered IP pairs observed. \\
  & Graph density      & Fraction of possible directed edges observed. \\
  & Maximum in-degree  & Most distinct senders to one IP. \\
  & Maximum out-degree & Most distinct destinations from one IP. \\

\SetCell[r=5]{c,m} Timing and roles
  & Mean arrival gap      & Mean time between consecutive packets. \\
  & Arrival gap variance  & Variance of interarrival times. \\
  & Arrival gap variation & Standard deviation of arrival gaps divided by their mean. \\
  & Producer hosts        & IPs classified as producers by bytes sent and received. \\
  & Consumer hosts        & IPs classified as consumers by bytes sent and received. \\

\SetCell[r=4]{c,m} Flow counts
  & Distinct flows      & Unique flows by source and destination IPs, ports, and protocol. \\
  & TCP flows           & Number of distinct TCP flows. \\
  & UDP flows           & Number of distinct UDP flows. \\
  & Bidirectional flows & Number of flows seen in both directions. \\

\SetCell[r=4]{c,m} Threat assessment
  & Benign traffic    & Whether the traffic is benign. \\
  & Port scanning     & Whether the traffic indicates a port scan. \\
  & Denial of service & Whether the traffic shows a denial-of-service pattern. \\
  & Beaconing         & Whether the traffic shows periodic beaconing. \\
\end{tblr}
\end{table}

\subsection{RQ1: Protection of Core Functionality}
\label{sec:ss-rq1}

To evaluate the effectiveness of \emph{SkillSplit}
in protecting core functionality, we investigate
whether the buyer can obtain the functional benefits
of a Skill without accessing the seller's core service.
By keeping the buyer-side Skill fixed and varying
only service access, we isolate the contribution
of the protected core operations.

\textbf{First}, \emph{SkillSplit} prevents the buyer
from retaining full-task completion benefits without
core service access.
As shown in Fig.~\ref{tab:ss-rq1}, enabling the core
service allows Codex and Claude Code to achieve
full-task completion rates of 37.5\% and 12.5\%,
respectively. Disabling the service reduces both
rates to zero, matching the no-Skill baseline.
Thus, 100\% of the observed full-task completion
gains disappear when access to the protected
operations is removed.
\textbf{Second}, task performance substantially
depends on the protected core functionality.
Despite possessing the same rewritten Skill,
disabling core access reduces the average subgoal
scores from 0.672 to 0.418 for Codex and from
0.493 to 0.286 for Claude Code, corresponding to
relative decreases of 37.8\% and 42.0\%,
respectively. Across both agents, the average
subgoal score decreases by 39.6\%.
\textbf{Third}, a substantial portion of the Skill's
functional value remains under the seller's control.
Relative to the no-Skill baseline, 68.0\% of the
aggregate subgoal completion gains disappear
when core access is disabled. Although the retained
auxiliary operations still facilitate partial task
progress, particularly for Codex, they are
insufficient to achieve full-task completion in
our experiments. These results demonstrate that
possessing the delivered Skill does not necessarily
grant access to its core functional benefits.

\begin{challengebox}
\textbf{Answer to RQ1:} Without core service access, buyers lose 100\%
of the observed full-task completion gains and
68.0\% of the aggregate subgoal completion gains
over the no-Skill baseline, demonstrating that
\emph{SkillSplit} retains substantial functional
value under the seller's control.
\end{challengebox}

\begin{figure}[h]
    \centering
    \includegraphics[width=\columnwidth]{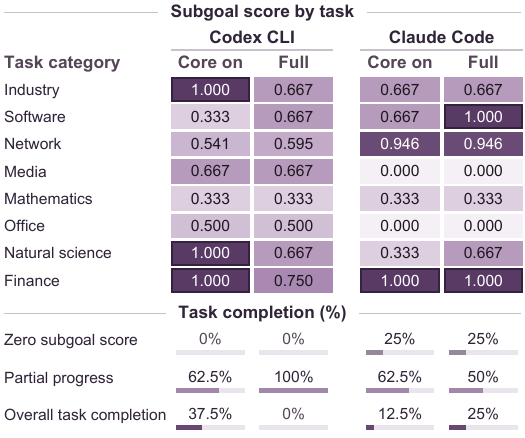}
    \caption{Task completion with core access enabled (Core on) or the complete Skill hosted by the seller (Full). Darker cells show higher per-task subgoal scores. The lower panel shows the percentage of tasks in each category: \cbox{rqTwoNone}~no subgoals completed, \cbox{rqTwoPartial}~partial progress, and \cbox{rqTwoComplete}~overall task completion.}
    \label{tab:ss-rq2}
\end{figure}


\subsection{RQ2: Task Completion after Partitioning}
\label{sec:ss-rq2}

To assess whether \emph{SkillSplit} preserves Skill 
functionality after partitioning, we compare the 
partitioned Skill with core access enabled against 
the complete Skill and no-Skill baselines under 
identical experimental settings. We report the unweighted mean subgoal completion score across tasks.

\textbf{First, \emph{SkillSplit} preserves most of 
the original task performance after partitioning.}
As shown in Table~\ref{tab:ss-rq2}, the partitioned 
Skills retain 98.5\% of the aggregate subgoal 
completion score achieved by the complete Skills. 
Specifically, Codex achieves a 10.9\% improvement 
(from 0.606 to 0.672), while Claude Code retains 
85.4\% of its original performance (from 0.577 
to 0.493). These results suggest that separating 
core functionalities from the original workflow 
largely preserves aggregate task performance, 
although the impact varies across agents.
\textbf{Second, the partitioned Skills retain 
substantial functional benefits over the no-Skill 
baseline.}
As shown in Table~\ref{tab:ss-rq1}, the partitioned 
Skills increase the average subgoal scores from 
0.146 to 0.672 for Codex and from 0.341 to 0.493 
for Claude Code, achieving 4.60$\times$ and 
1.45$\times$ their respective baseline scores. 
These results demonstrate that agents can still 
benefit from Skills without directly accessing 
their core implementations.

\begin{challengebox}
\textbf{Answer to RQ2:}
\emph{SkillSplit} retains 98.5\% of the aggregate 
subgoal completion score of the original Skills 
while keeping core implementations on the seller's 
server, largely preserving Skill utility.
\end{challengebox}

\begin{figure*}[h]
  \centering
  \includegraphics[width=\textwidth]{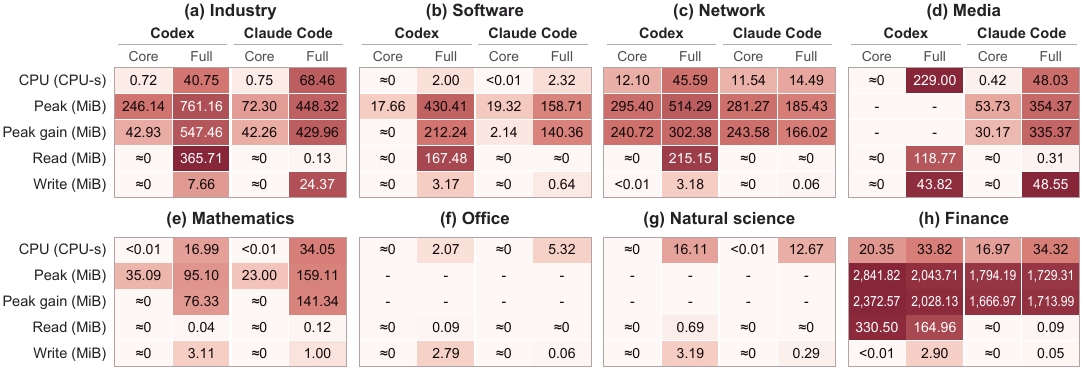}
  \caption{Seller resource use across all task categories. Core covers only core execution, and Full covers the agent run with the complete Skill. CPU reports process time in CPU seconds. Peak and Peak gain denote peak observed memory and its increase above baseline. Memory and block reads \& writes are in MiB. Dashes mark unobserved values.}
  \label{fig:ss-rq3}

  \ifdefined\Description
    \Description{Eight heatmaps compare seller resource use for Codex
    and Claude Code under two deployments. Each panel presents one task and
    reports CPU time, peak memory, peak memory increase, and block
    device reads and writes. On finance, both agents complete the task
    under both deployments. Executing the core on demand uses less
    seller CPU time but reaches a higher peak memory for both agents.}
  \fi
\end{figure*}

\subsection{RQ3: Seller-Server Resource Cost}
\label{sec:ss-rq3}

To assess the resource implications of protecting 
core functionalities, we compare on-demand core 
execution with hosting the complete Skill on the 
seller's server. We measure seller-side CPU time, 
peak memory, peak memory increase above the baseline, 
and block device reads and writes. For the partitioned 
Skill, we measure the intervals during which core 
operations are executed; for the complete Skill, 
we measure the entire agent run. CPU time is reported 
in CPU seconds, and memory and I/O in MiB. Memory 
is sampled every 50~ms and at the boundaries of 
each measured interval. We also compare cumulative 
input and output tokens across the task agent's 
LLM requests under both deployments.

\begin{figure*}[h]
    \centerline{\includegraphics[width=\textwidth]
    {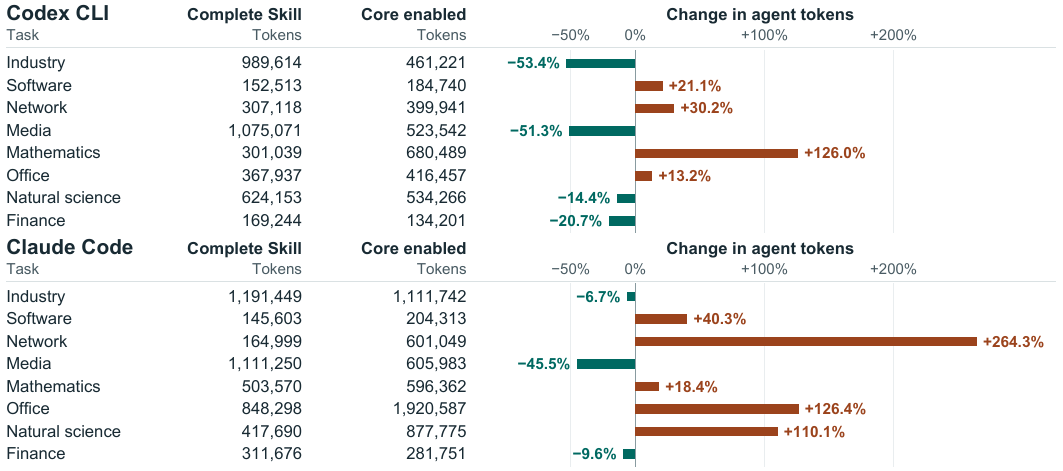}}
    \caption{Change in agent token consumption after 
    Skill partitioning. Bars show the percentage 
    change in token consumption relative to the 
    complete Skill deployment. Leftward bars indicate 
    reduced token consumption.}
    \label{fig:ss-agent-tokens}
\end{figure*}

\textbf{First}, \emph{SkillSplit} consistently reduces 
seller-side CPU consumption.
As shown in Fig.~\ref{fig:ss-rq3}, serving only 
core operations reduces seller CPU time in all 
comparisons. For example, CPU time decreases from 
68.46 to 0.75 CPU seconds (98.9\%) on the industry 
task with Claude Code, and from 45.59 to 12.10 
CPU seconds (73.5\%) on network analysis with Codex. 
This reduction is primarily attributable to executing 
noncore operations on the buyer's side rather than 
hosting the entire agent workflow on the seller's 
server. These measurements capture resource consumption 
up to task termination.
\textbf{Second}, \emph{SkillSplit} reduces seller-side 
CPU consumption even when achieving the same task 
outcome.
We use the finance task, which both agents successfully 
complete under both deployments, to control for 
differences in task completion. As shown in 
Fig.~\ref{fig:ss-rq3}, Claude Code requires 
only 16.97 CPU seconds on the seller's server 
after partitioning, compared with 34.32 CPU seconds 
under the complete Skill deployment, representing 
a 50.6\% reduction for the same task outcome.
Partitioning also changes seller-side I/O patterns. 
For Codex, block writes decrease from 2.90 MiB 
to less than 0.01 MiB, whereas block reads increase 
from 164.96 MiB to 330.50 MiB. For Claude Code, 
both reads and writes decrease to nearly zero. 
These results indicate that partitioning consistently 
reduces seller CPU consumption in our experiments, 
but its impact on other resources depends on the 
underlying execution.
\textbf{Third}, Skill partitioning does not necessarily 
increase the task agent's token consumption.
As shown in Fig.~\ref{fig:ss-agent-tokens}, token 
consumption decreases in 7 of the 16 agent--task 
comparisons. In particular, Claude Code consumes 
9.6\% fewer tokens on the finance task while 
completing all four subgoals under both deployments. 
Similarly, Codex consumes 51.3\% fewer tokens on 
the media task while maintaining the same subgoal 
score of 0.667. These results suggest that reducing 
seller-side computation does not necessarily come 
at the cost of increased agent token consumption, 
although the token savings are task-dependent.

\begin{challengebox}
\textbf{Answer to RQ3:}
\emph{SkillSplit} reduces seller-side CPU consumption 
in all evaluated cases, including a 50.6\% reduction 
for an identical successful task outcome, without 
necessarily increasing agent token consumption.
\end{challengebox}

\section{Related Work}
\textbf{Traditional program partitioning.} Security constraints and computation and communication costs guide program partitioning. Privtrans~\cite{privtrans}, Swift~\cite{swift07}, Glamdring~\cite{glamdring}, and Privagic~\cite{privagic} use annotations or secure types to place code and data under privilege or confidentiality constraints. Program-mandering~\cite{programmandering} and Wishbone~\cite{wishbone} use integer optimization to balance security with performance and computation with communication, respectively. For mobile offloading, MAUI~\cite{maui}, CloneCloud~\cite{clonecloud}, Odessa~\cite{odessa}, and DPartner~\cite{dpartner} use measured or predicted costs to select computations for remote execution, improving performance or saving device energy.
\textbf{Protecting Agent Skills.} SkillMarker~\cite{skillmarker} verifies ownership through text watermarks, and SkillCODER~\cite{skillcoder} traces leaks through buyer-specific fingerprints. Both leave delivered rules readable and copyable. Sealed Skills~\cite{sealed} restricts decryption to a designated provider, but whole-Skill encryption alone neither identifies steps for local execution nor reduces server workload. Skill-as-API~\cite{skillapi} keeps implementations with the owner and exposes a remote interface, leaving the partition boundary unspecified. \emph{SkillSplit} automatically partitions unannotated Skills, keeping documented core rules and their script implementations on the seller's server. It derives return values from the buyer's next step so buyers can invoke core operations on demand within their own agent workflows.

\section{Conclusion}
In this paper, we present \emph{SkillSplit}, an 
automatic partitioning framework for protecting 
the core functionalities of Agent Skills while 
preserving local execution. By identifying core 
functionalities based on advertised capabilities 
and analyzing their implementations across 
instructions and scripts, \emph{SkillSplit} 
selectively retains core logic on the 
seller's server and enables buyers to invoke 
protected operations on demand. Our evaluation 
demonstrates that \emph{SkillSplit} retains 
substantial functional value under the seller's 
control while preserving most of the original 
task performance and reducing seller-side 
computational costs. This work provides a 
practical foundation for protecting proprietary 
expertise in emerging commercial Agent Skill 
ecosystems.


\section*{AI Tool Usage}
We use AI for readability improvements, without changing the original meaning or introducing new intellectual content.

\bibliographystyle{IEEEtran}
\bibliography{references}

@electronic{agentskills,
  author       = {{Agent Skills}},
  title        = {{Agent Skills} Specification},
  url          = {https://agentskills.io/specification},
  note         = {Accessed: Nov. 21, 2026}
}

@misc{skillmarker,
  author       = {Tang, Alan and
                Wang, Lifeng and
                Wu, Gang and
                Zhang, Tao and
                Jia, Yantao and
                Zhu, Xiaofeng},
  title        = {{SkillMarker}: A {KGW}-Based Watermarking Method for {Agent Skill} Ownership Verification},
  howpublished = {arXiv:2610.15725, version 2},
  year         = {2026},
  url          = {https://arxiv.org/abs/2610.15725v2}
}

@misc{sealed,
  author       = {Rodriguez, Alex M.},
  title        = {{Sealed Skills}: Provider-Bound Encryption for {LLM} Agent Skills, and the Limits of Confidential Context},
  howpublished = {Preprint, version 1.0},
  month        = sep,
  year         = {2026},
  url          = {https://www.inceptumrex.com/papers/sealed-skills}
}

@misc{skillapi,
  author       = {Zhao, Ziwei and
                Gu, Yu and
                Liang, Haojun and
                Zhang, Chen and
                Ding, Xizhi},
  title        = {{Skill-as-API}: Confidential Multi-Agent Coordination for Agentic Software Engineering},
  howpublished = {arXiv:2609.01677},
  year         = {2026},
  url          = {https://arxiv.org/abs/2609.01677}
}

@electronic{skillapiimpl,
  author = {Zhao, Ziwei and Gu, Yu and Liang, Haojun and Zhang, Chen and Ding, Xizhi},
  title = {{Skill-as-API}: Reference Implementation},
  url = {https://github.com/HAOJUN-LIANG/Skill-as-API},
  note = {Accessed: Nov. 22, 2026}
}

@electronic{skillengineering,
  author = {{Anthropic}},
  title = {Equipping Agents for the Real World with {Agent Skills}},
  year = {2025},
  month = oct,
  url = {https://www.anthropic.com/engineering/equipping-agents-for-the-real-world-with-agent-skills}
}

@inproceedings{react,
  author = {Yao, Shunyu and Zhao, Jeffrey and Yu, Dian and Du, Nan and Shafran, Izhak and Narasimhan, Karthik and Cao, Yuan},
  title = {{ReAct}: Synergizing Reasoning and Acting in Language Models},
  booktitle = {International Conference on Learning Representations},
  year = {2023},
  url = {https://openreview.net/forum?id=WE_vluYUL-X}
}

@electronic{mcpmarket,
  author = {{MCP Market}},
  title = {Sell Your Agent Skills},
  url = {https://mcpmarket.com/sell},
  note = {Accessed: Nov. 22, 2026}
}

@electronic{skillvaultterms,
  author = {{White Elk LLC}},
  title = {{Skill Vault: Terms of Service}},
  year = {2026},
  url = {https://skillvault.md/terms},
  note = {Accessed: Nov. 22, 2026}
}

@electronic{claudeskillsharing,
  author = {{Anthropic}},
  title = {{Use Skills in Claude}},
  url = {https://support.claude.com/en/articles/12512180-use-skills-in-claude},
  note = {Accessed: Nov. 22, 2026}
}

@electronic{apifyagents,
  author = {{Apify}},
  title = {{Connect Your AI Agent to Apify}},
  url = {https://docs.apify.com/agents},
  note = {Accessed: Nov. 22, 2026}
}

@misc{openai2026gpt6sol,
  author = {OpenAI},
  title  = {Introducing {GPT-6 Sol} and {Luna}},
  year   = {2026},
  url    = {https://openai.com/index/introducing-gpt-6-sol-and-luna/?utm_source=chatgpt.com}
}

@misc{anthropic2026sonnet5,
  author = {Anthropic},
  title  = {Introducing {Claude Sonnet 5}},
  year   = {2026},
  url    = {https://www.anthropic.com/news/claude-sonnet-5?utm_source=chatgpt.com}
}

@misc{anthropic2025skills,
  author       = {Zhang, Barry and Lazuka, Keith and Murag, Mahesh},
  title        = {Equipping agents for the real world with Agent Skills},
  howpublished = {Anthropic},
  year         = {2025},
  url          = {https://www.anthropic.com/research/equipping-agents-for-the-real-world-with-agent-skills}
}

@inproceedings{swift07,
author = {Chong, Stephen and Liu, Jed and Myers, Andrew C. and Qi, Xin and Vikram, K. and Zheng, Lantian and Zheng, Xin},
title = {Secure web applications via automatic partitioning},
year = {2007},
isbn = {9781595935915},
publisher = {Association for Computing Machinery},
address = {New York, NY, USA},
url = {https://doi.org/10.1145/1294261.1294265},
doi = {10.1145/1294261.1294265},
booktitle = {Proceedings of Twenty-First ACM SIGOPS Symposium on Operating Systems Principles},
pages = {31–44},
numpages = {14},
location = {Stevenson, Washington, USA},
series = {SOSP '07}
}

@misc{skillsbench,
      title={SkillsBench: Benchmarking How Well Agent Skills Work Across Diverse Tasks}, 
      author={Xiangyi Li and Yimin Liu and Wenbo Chen and Bingran You and Zonglin Di and Yifeng He and Shenghan Zheng and Kyoung Whan Choe and Jiankai Sun and Shuyi Wang and Chujun Tao and Binxu Li and Xuandong Zhao and Hejia Geng and Xiaojun Wu and Junwei Zhou and Xiaokun Chen and Hanwen Xing and Yubo Li and Qunhong Zeng and Di Wang and Yuanli Wang and Roey Ben Chaim and Penghao Jiang and Haotian Shen and Luyang Kong and Xinyi Liu and Runhui Wang and Xuanqing Liu and Jiachen Li and Xin Lan and Yueqian Lin and Wengao Ye and Junwei He and Songlin Li and Yue Zhang and Yipeng Gao and Yijiang Li and Ze Ma and Liqiang Jing and Tianyu Wang and Kaixin Li and Yiqi Xue and Haoran Lyu and Yizhuo He and Yuchen Tian and Shutong Wu and Bowei Wang and Yixuan Gao and Bo Chen and Litong Liu and Sikai Cheng and Jiajun Bao and Shuaicheng Tong and Shuwen Xu and Terry Yue Zhuo and Tinghan Ye and Qi Qi and Miao Li and Longtai Liao and Zelin Tan and Chang Shi and Xilin Tang and Srinath Tankasala and Boqin Yuan and Yaoyao Qian and Jianhong Tu and Chenguang Wang and Yizhou Sun and Wei Wang and Aaron Taylor and Ziyue Yang and Changkun Guan and Zhikang Dong and Xinyu Zhang and Steven Dillmann and Han-chung Lee and Dawn Song},
      year={2026},
      eprint={2602.12670},
      archivePrefix={arXiv},
      primaryClass={cs.AI},
      url={https://arxiv.org/abs/2602.12670}, 
}

@misc{openai2025codex,
  author = {{OpenAI}},
  title  = {Introducing {OpenAI o3} and {o4-mini}},
  year   = {2025},
  url    = {https://openai.com/index/introducing-o3-and-o4-mini/}
}

@misc{anthropic2025claudecode,
  author = {{Anthropic}},
  title  = {{Claude 3.7 Sonnet} and {Claude Code}},
  year   = {2025},
  url    = {https://www.anthropic.com/news/claude-3-7-sonnet}
}

@misc{clawhubAcceptableUsage,
  author       = {ClawHub},
  title        = {{ClawHub Acceptable Usage}},
  year         = {2026},
  howpublished = {\url{https://github.com/openclaw/clawhub/blob/main/docs/acceptable-usage.md}}
}

@inproceedings {privtrans,
author = {David Brumley and Dawn Song},
title = {Privtrans: Automatically Partitioning Programs for Privilege Separation},
booktitle = {13th USENIX Security Symposium (USENIX Security 04)},
year = {2004},
address = {San Diego, CA},
url = {https://www.usenix.org/conference/13th-usenix-security-symposium/privtrans-automatically-partitioning-programs-privilege},
publisher = {USENIX Association},
month = aug
}

@inproceedings{maui,
author = {Cuervo, Eduardo and Balasubramanian, Aruna and Cho, Dae-ki and Wolman, Alec and Saroiu, Stefan and Chandra, Ranveer and Bahl, Paramvir},
title = {MAUI: Making Smartphones Last Longer with Code Offload},
booktitle = {ACM MobiSys 2010},
year = {2010},
month = {June},
publisher = {Association for Computing Machinery, Inc.},
url = {https://www.microsoft.com/en-us/research/publication/maui-making-smartphones-last-longer-with-code-offload/},
}

@inproceedings{clonecloud,
  title={Clonecloud: elastic execution between mobile device and cloud},
  author={Chun, Byung-Gon and Ihm, Sunghwan and Maniatis, Petros and Naik, Mayur and Patti, Ashwin},
  booktitle={Proceedings of the sixth conference on Computer systems},
  pages={301--314},
  year={2011}
}

@inproceedings{skillcoder,
author = {Huang, Enhao and Xia, Chunshu and Li, Yiming and Yang, Yuchen and Yang, Bingrun and Qin, Zhan and Tao, Dacheng and Ren, Kui},
title = {SkillCODER: Towards Auditing and Attribution of Copyright Infringement in LLM Agent Skills},
year = {2026},
isbn = {9798400728716},
publisher = {Association for Computing Machinery},
address = {New York, NY, USA},
url = {https://doi.org/10.1145/3830454.3846644},
doi = {10.1145/3830454.3846644},
booktitle = {Proceedings of the 2026 ACM SIGSAC Conference on Computer and Communications Security},
pages = {6460–6474},
numpages = {15},
location = {The Hague, Netherlands},
series = {CCS '26}
}

@online{agentskillsoverview,
  author = {Agent Skills},
  title  = {Agent Skills Overview},
  year   = {2026},
  url    = {https://agentskills.io/home}
}

@online{githubcopilotskills,
  author = {GitHub},
  title  = {Adding agent skills for GitHub Copilot CLI},
  year   = {2026},
  url    = {https://docs.github.com/en/copilot/how-tos/copilot-cli/customize-copilot/add-skills}
}

@online{alibabacloudskills,
  author = {Alibaba Cloud},
  title  = {What are Agent Skills?},
  year   = {2026},
  month  = sep,
  url    = {https://www.alibabacloud.com/help/en/skillsportal/understand-agent-skills}
}

@online{aiagentmarketterms,
  author = {AI Agent Marketplace},
  title  = {Terms \& Privacy Policy},
  year   = {2026},
  month  = jun,
  url    = {https://theaiagentmarketplace.com/terms/}
}

@online{techneskillsterms,
  author = {Techne Skills},
  title  = {Terms of Service},
  year   = {2026},
  month  = may,
  url    = {https://techneskills.ai/legal/terms}
}

@online{wipotradesecrets,
  author = {World Intellectual Property Organization},
  title  = {Frequently Asked Questions: Trade Secrets Basics},
  url    = {https://www.wipo.int/en/web/trade-secrets/tradesecrets_faqs}
}

@inproceedings{glamdring,
author = {Lind, Joshua and Priebe, Christian and Muthukumaran, Divya and O'Keeffe, Dan and Aublin, Pierre-Louis and Kelbert, Florian and Reiher, Tobias and Goltzsche, David and Eyers, David and Kapitza, R{\"u}diger and Fetzer, Christof and Pietzuch, Peter},
title = {Glamdring: automatic application partitioning for intel SGX},
year = {2017},
isbn = {9781931971386},
publisher = {USENIX Association},
address = {USA},
booktitle = {Proceedings of the 2017 USENIX Conference on Usenix Annual Technical Conference},
pages = {285–298},
numpages = {14},
location = {Santa Clara, CA, USA},
series = {USENIX ATC '17}
}

@inproceedings{privagic,
  title={Privagic: automatic code partitioning with explicit secure typing},
  author={Tanigassalame, Subashiny and Pipereau, Yohan and Chader, Adam and Toljaga, Jana and Thomas, Ga{\"e}l},
  booktitle={Proceedings of the 25th International Middleware Conference},
  pages={199--210},
  year={2024}
}

@inproceedings{programmandering,
  title={Program-mandering: Quantitative privilege separation},
  author={Liu, Shen and Zeng, Dongrui and Huang, Yongzhe and Capobianco, Frank and McCamant, Stephen and Jaeger, Trent and Tan, Gang},
  booktitle={Proceedings of the 2019 ACM SIGSAC Conference on Computer and Communications Security},
  pages={1023--1040},
  year={2019}
}

@inproceedings{wishbone,
  title={Wishbone: Profile-based Partitioning for Sensornet Applications.},
  author={Newton, Ryan and Toledo, Sivan and Girod, Lewis and Balakrishnan, Hari and Madden, Samuel},
  booktitle={NSDI},
  volume={9},
  pages={395--408},
  year={2009}
}

@inproceedings{odessa,
  title={Odessa: enabling interactive perception applications on mobile devices},
  author={Ra, Moo-Ryong and Sheth, Anmol and Mummert, Lily and Pillai, Padmanabhan and Wetherall, David and Govindan, Ramesh},
  booktitle={Proceedings of the 9th international conference on Mobile systems, applications, and services},
  pages={43--56},
  year={2011}
}

@article{dpartner,
author = {Zhang, Ying and Huang, Gang and Liu, Xuanzhe and Zhang, Wei and Mei, Hong and Yang, Shunxiang},
title = {Refactoring android Java code for on-demand computation offloading},
year = {2012},
issue_date = {October 2012},
publisher = {Association for Computing Machinery},
address = {New York, NY, USA},
volume = {47},
number = {10},
issn = {0362-1340},
url = {https://doi.org/10.1145/2398857.2384634},
doi = {10.1145/2398857.2384634},
journal = {SIGPLAN Not.},
month = oct,
pages = {233–248},
numpages = {16}
}

\end{document}